\documentclass[%
 reprint,
superscriptaddress,
 raggedbottom,
 amsmath,amssymb,
aps,
prb,
]{revtex4-2}
\usepackage{bm,latexsym,mathrsfs,enumerate}
\usepackage{graphicx, xcolor}
\usepackage{dcolumn}
\usepackage{bm}
\usepackage{hyperref}
\usepackage[T1]{fontenc}
\usepackage[mathlines]{lineno}

\usepackage{eso-pic}

\AddToShipoutPictureFG{%
  \AtPageUpperLeft{%
    \raisebox{-10mm}[0pt][0pt]{%
      \makebox[\paperwidth][c]{%
      }%
    }%
  }%
}

\usepackage{tikz}

\newcommand{\colordot}[1]{ \tikz[baseline=-0.55ex]
  \draw[draw=black, fill=#1, line width=0.4pt] (0,0) circle (0.65ex);}

\usepackage[dvipsnames]{xcolor}
\usepackage[normalem]{ulem}

\begin{document}

\title{Surface–Bulk Topology of Bloch Points}

\author{Yuri Tikhonov}
\affiliation{Jo\v{z}ef Stefan Institute, Jamova Cesta 39, Ljubljana 1000, Slovenia}

\author{Anna Razumnaya}%
\email[Corresponding author:]{anna.razumnaya@ijs.si}
\affiliation{Jo\v{z}ef Stefan Institute, Jamova Cesta 39, Ljubljana 1000, Slovenia} 

\author{Oleg A. Tretiakov}%
\affiliation{School of Physics, The University of New South Wales,
Sydney, New South Wales 2052, Australia}

\author{Dmitrii Naidenko}
\affiliation{Jo\v{z}ef Stefan Institute, Jamova Cesta 39, Ljubljana 1000, Slovenia}

\author{Boris Khesin}
\affiliation{Department of Mathematics, University of Toronto,  Toronto, ON M5S 2E4, Canada}

\author{Igor Lukyanchuk}
\affiliation{Universit{\'e} de Picardie Jules Verne, Amiens 80039, France}

\begin{abstract}
Modern three-dimensional magnetic imaging has made it possible to reconstruct the complex organization of magnetic textures in finite magnetic particles. A fundamental question is how the experimentally accessible magnetization field at the particle surface constrains the field structure in its interior. Here, using the Poincaré--Hopf approach, we derive general surface--bulk relations for finite magnetic particles with arbitrary topology and boundary magnetization, including Bloch points located both in the volume and at the surface-isolated magnetization singularities carrying three-dimensional topological charge. The resulting topological balance is expressed entirely through locally identifiable surface characteristics and connects the global topological constraint with local Bloch-point morphology across different physical regimes. As a practical consequence, one can infer the net charge of hidden Bloch points and the range of their possible morphologies directly from surface data, without reconstructing the complete 3D magnetization field.
\end{abstract}


\maketitle

Recent advances in the determination of internal magnetic
structure have provided direct access to its topological organization.
Magnetic vector tomography, in particular, enables the reconstruction of
full magnetization fields in nanoscale and microscale patterns
\cite{Donnelly2017,HierroRodriguez2020}, revealing vortex rings
\cite{Donnelly2021}, skyrmion tubes \cite{Wolf2022}, Hopfions
\cite{Kent2021,Zheng2023}, and increasingly complex spin textures stabilized
by confinement and spatial geometry \cite{Gobel2021, Volkov2024}. For finite magnetic
structures, the surface shapes the underlying magnetic texture and
encodes information about its topology
\cite{Beg2019,HierroRodriguez2020,RuizGomez2025}.

Bloch points are fundamental organizing elements of three-dimensional (3D)
magnetic textures. Introduced in micromagnetism as isolated point
singularities of the magnetization field
\cite{Feldtkeller1965,Doring1968}, they mediate changes of magnetic
topology \cite{Thiaville2003,Tretiakov2007}. Bloch points have now been directly resolved in 3D
magnetic structures \cite{Donnelly2017,Hermosa2023} and occur in vortex,
skyrmion, and other confined textures
\cite{Pylypovskyi2012,Beg2019,Charilaou2020,Birch2022,RuizGomez2025}.
Bloch points can exhibit a variety of local morphologies beyond the
radial hedgehog, differing in polarity, vorticity, and helicity, with the
realized configuration strongly influenced by magnetostatic interactions
and geometry \cite{Elias2011,Tejo2021,RuizGomez2025}.

Individual Bloch points have been identified directly within
reconstructed 3D magnetization fields, revealing topological dipoles and
more complex combinations of singularities
\cite{Donnelly2017,Hermosa2023}. Different local Bloch-point morphologies,
including hyperbolic structures, have also been resolved
\cite{HermosaMunoz2024}. Beyond observation, geometry and confinement can
stabilize and position Bloch points; curvature can tailor the energy
landscape of Bloch-point domain walls \cite{RuizGomez2025}, and designed
geometrical boundary conditions can select their polarity, circulation,
helicity, and position in 3D nanomagnetic architectures
\cite{Leo2026}.

Topology provides a powerful framework for characterizing such textures
through their singularities and the global constraints linking different
parts of the system. 
Building on the foundational results of Poincar\'e,
Brouwer, and Hopf \cite{Poincare1881,Brouwer1911,Hopf1927}, index relations
were extended to vector fields on manifolds with boundary
\cite{Pugh1968,Kamae2008}. Morse theory provides complementary information on the local structure
of critical points \cite{Morse1929,Nicolaescu2020}.
These ideas have found applications in several areas of physics. 
In solar magnetism, photospheric boundary structure was related
to magnetic nulls in the overlying volume \cite{Molodenskii1977}, and in
superfluid $^3$He surface topology was related to boundary singularities
of the order parameter \cite{Mermin1977,Volovik1978}. In liquid crystals,
surface--bulk defect relations were developed for apolar nematic droplets
under uniform director anchoring~\cite{Volovik1983}.

In micromagnetics, Bloch points were characterized by a winding number
\cite{Feldtkeller1965}, and the degree of the normalized magnetization
on a closed surface was subsequently related to the algebraic
charge of the enclosed Bloch points \cite{Kotiuga1989}. Related topological
constraints have been applied experimentally to magnetic structures with
predominantly tangential surface textures \cite{Volkov2024,Gusakova2025}. For finite
magnetic particles, connecting surface and bulk singularities for arbitrary
boundary magnetization and general particle topology presents a more general
topological challenge.

Here we formulate a general surface--bulk description for finite magnetic
particles of arbitrary topology and with arbitrary boundary magnetization,
including Bloch points located both in the volume and at the surface.
Using the Poincar\'e--Hopf framework, we establish an index balance between
surface and bulk singularities in terms of locally identifiable surface
characteristics. This relation also connects the global index balance with
local Bloch-point morphology and with physical constraints on the
configurations that can be realized. As a practical consequence, information about hidden Bloch points and
constraints on their morphology can be inferred directly from surface data,
without reconstructing the complete 3D magnetization field.

\begin{figure}[!hb]
\centering
\includegraphics[width=0.9\columnwidth]{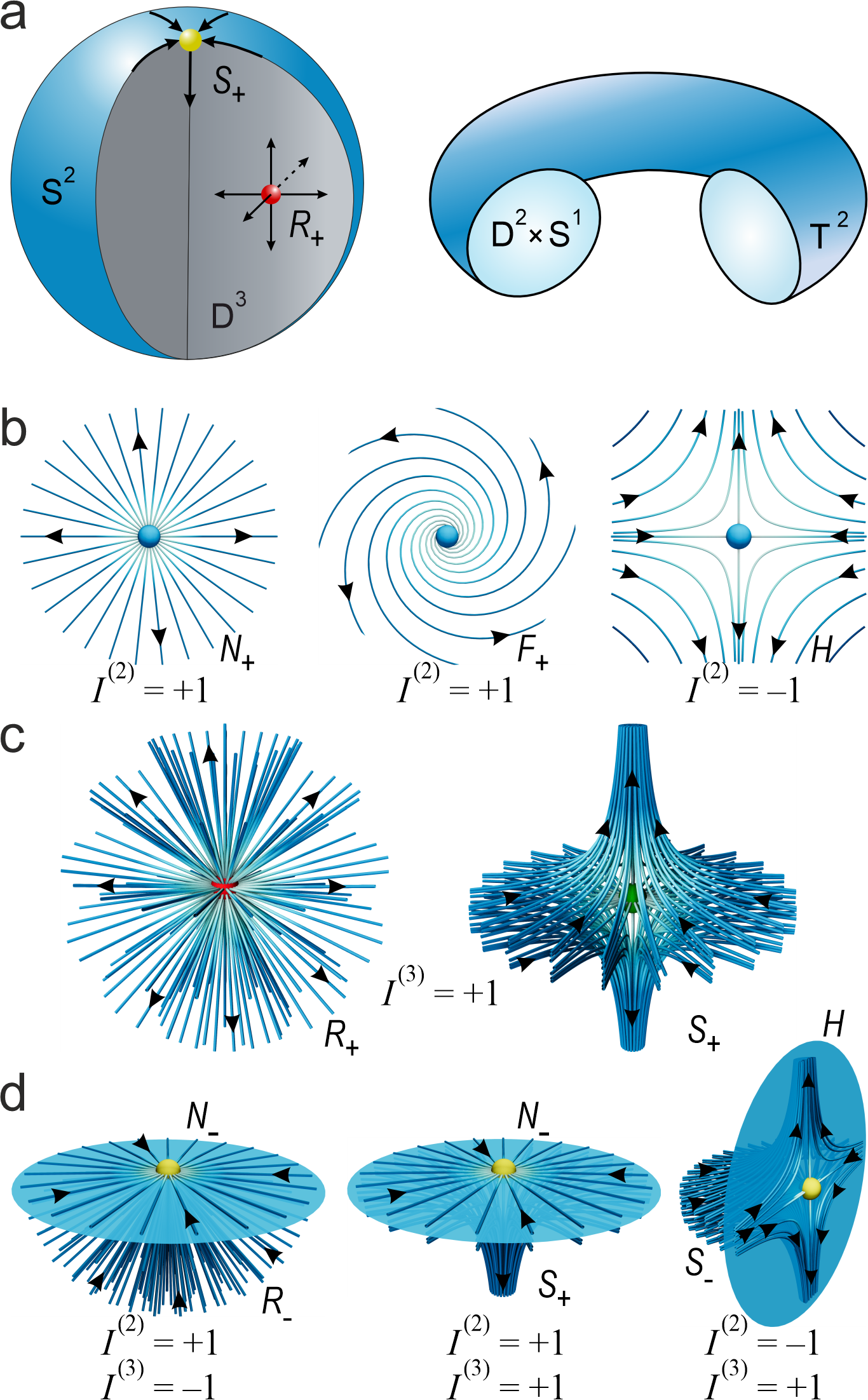}
\caption{Topology and local morphology of characteristic singularities. 
\textbf{a,} Representative particle manifolds: a solid ball $\mathrm{D}^3$ with boundary $\mathrm{S}^2$ and surface and volume Bloch points, $S+$ and $R_+$, and a solid torus $\mathrm{D}^2\times \mathrm{S}^1$ with boundary $\mathrm{T}^2$. 
\textbf{b,} Representative singularities of a 2D vector field: an outgoing node $N_+$ and a focus $F_+$ with $I^{(2)}=+1$, and a hyperbolic singularity $H$ with $I^{(2)}=-1$. Reversing the field direction transforms $N_+\to N_-$ and $F_+\to F_-$, but does not change the sign of $I^{(2)}$.
\textbf{c,} Representative volume Bloch point structures with $I^{(3)}=+1$: radial repelling $R_+$ and saddle $S_+$ types. The corresponding structures $R_-$ and  $S_-$,  with
$I^{(3)}=-1$ are obtained by reversing the vector-field direction.
\textbf{d,} Representative surface Bloch points obtained by truncating 3D singular structures at the particle boundary; the corresponding $I^{(2)}$ and $I^{(3)}$ indices characterize the tangential surface field and its 3D continuation, respectively.}
\label{FigPoints}
\end{figure}

\paragraph*{Particle topology.}

We first recall a few concepts of differential topology \cite{Milnor1965} relevant to our approach. In topological analysis, the shape of a physical sample is represented as a manifold, $\mathcal{M}$. Manifolds can be closed, without boundary, such as the 2D sphere $\mathrm S^2$ or a donut surface, the torus $\mathrm T^2$, or have a nonempty boundary $\partial\mathcal{M}$, such as the 3D solid ball $\mathrm{D}^3$ or a donut interior, the solid torus $\mathrm D^2\times \mathrm S^1$, with $\partial \mathrm D^3=\mathrm S^2$ and $\partial(\mathrm D^2\times \mathrm S^1)=\mathrm T^2$, see Fig.~\ref{FigPoints}a.

A fundamental topological invariant characterizing a manifold is the
Euler characteristic, $\chi$, which provides a quantitative
characteristic of its topological complexity, such as the presence of
holes or handles. It depends only on the topology of the space and
remains unchanged under continuous deformations. For a closed spherical
surface $\chi(\mathrm{S}^2)=2$, whereas for a torus
$\chi(\mathrm{T}^2)=0$. A 3D particle with ball topology has
$\chi(\mathrm{D}^3)=1$, while a solid torus has
$\chi(\mathrm{D}^2\times\mathrm{S}^1)=0$. These examples illustrate the general relation between the Euler
characteristics of a compact 3D manifold and its boundary,
$\chi(\partial\mathcal M)=2\chi(\mathcal M)$ \cite{Milnor1965}.

\paragraph*{Bloch-point indices and morphology.}

The magnetization distribution in a sample is described by a vector field
$\mathbf M$ defined on a manifold $\mathcal M$ of dimension $\nu$, with
$\nu=3$ in the bulk and $\nu=2$ for the tangential field on the surface. 
An isolated nondegenerate zero $\mathbf r_i$ of $\mathbf M (\mathbf{r})$
is a singularity; in 3D magnetic systems such singularities are
Bloch points (Fig.~\ref{FigPoints}a).
If the unit field $\mathbf m=\mathbf M/|\mathbf M|$ is used to characterize
the magnetization, a smooth continuation of the underlying variable-magnitude field $\mathbf M$ through
the zero is assumed near each Bloch point \cite{Kuchkin2026}. 

The local properties of a nondegenerate singularity are
determined by the eigenvalue spectrum $\{\lambda_\mu\}$ at $\mathbf r_i$ of its Jacobian
matrix, $\hat J(\mathbf r_i)=(\partial_\alpha M_\beta)_{\mathbf r_i}$
\cite{Arnold1992}. Its key topological characteristic is the Poincar\'e
index, a local invariant preserved under smooth perturbations of the field.
For a nondegenerate singularity, it can be evaluated as:
\begin{equation}
I_i^{(\nu)}
=
\operatorname{sgn}\det \hat J(\mathbf r_i)
=
\operatorname{sgn}\prod_{\mu=1}^{\nu}\lambda_\mu.
\label{EqIndex}
\end{equation}
The eigenvalues themselves provide a more detailed morphological characterization of the singularity. In general, they may be real or occur as complex-conjugate pairs, $\lambda_{\mu,\pm}=\lambda'_\mu\pm i\lambda''_\mu$. The signs of the real parts $\lambda'_\mu$ determine the local attracting or repelling character of the field along the corresponding eigen-directions, while the imaginary parts $\lambda''_\mu$, if present, introduce a focal or rotational component.

Typical representatives of 2D singularities are shown in
Fig.~\ref{FigPoints}b. 
Outgoing nodes $N_+$ and foci $F_+$,
with $\lambda'_{1,2}>0$, have $I^{(2)}=+1$, whereas hyperbolic points $H$,
characterized by different signs of $\lambda'_1$ and $\lambda'_2$, have
$I^{(2)}=-1$. $N_+$ differs from $F_+$ by the rotational component
associated with the imaginary parts of the eigenvalues. Reversal of the
field changes the signs of both $\lambda'_1$ and $\lambda'_2$, transforming
the outgoing node $N_+$ and focus $F_+$ into the incoming node $N_-$ and
focus $F_-$, respectively, while leaving $I^{(2)}$ unchanged for all
corresponding structures.

Typical 3D Bloch-point structures with $I^{(3)}=+1$ are shown in
Fig.~\ref{FigPoints}c. For real eigenvalues, they include a repelling radial
point $R_+$, with $\lambda'_{1,2,3}>0$, and a saddle $S_+$, with one positive
and two negative $\lambda'_\mu$. Imaginary parts $\lambda''_\mu$, if present,
add a focal or twisted component to these morphologies without changing the
index. The corresponding $I^{(3)}=-1$ structures, an attracting radial point
$R_-$ and a saddle $S_-$, are obtained by reversing the field direction,
which changes the signs of all $\lambda'_\mu$.

A bulk Bloch point may be pinned at the surface,
becoming a  surface Bloch point. Its 3D index $I^{(3)}$ is
preserved in this process and is defined by the local continuation of the
truncated 3D structure through the boundary. At the surface,
the point is additionally characterized by a generally independent
2D index $I^{(2)}$ of the tangential surface field, see
Fig.~\ref{FigPoints}d.

\paragraph*{Degree of the boundary mapping.}
A global connection between the surface field and the Bloch-point
topology in the particle is provided by the degree of the boundary
mapping~\cite{Feldtkeller1965,Kotiuga1989,Nagaosa2020}. If the magnetization is nonzero on
$\partial\mathcal M$, the normalized field $\mathbf m$ defines a mapping
$\partial\mathcal M\to \mathrm{S}^2$. For a sufficiently small sphere enclosing
a single isolated Bloch point, the degree of the corresponding mapping
equals its Poincar\'e index $I^{(3)}$. For the full particle boundary, the
degree equals the algebraic sum of the 3D Poincar\'e indices of all
enclosed Bloch points, giving the net volume Bloch-point charge of the
particle, $\sum_{\mathcal M} I_i^{(3)}$.

When part of the Bloch points is located directly on the boundary, the mapping
becomes singular at these points. In the presence of such surface singularities, an integral
representation of the degree requires a local regularization, with each
boundary Bloch point contributing one half of the index of its completed
3D continuation. Accordingly,
\begin{equation}
\sum_{\mathcal M} I_i^{(3)}
+\frac12\sum_{\partial\mathcal M} I_j^{(3)}
=
\frac{1}{4\pi}
\int_{\partial\mathcal M}^{\rm reg}
\mathbf m\cdot
(\partial_u\mathbf m\times\partial_v\mathbf m)\,du\,dv ,
\label{EqBrouwerDegree}
\end{equation}
where $(u,v)$ are oriented local coordinates on the particle boundary.

Application of Eq.~\eqref{EqBrouwerDegree} requires
evaluation of a nontrivial integral over the entire boundary. Below we
derive a local surface--bulk relation in terms of the Poincar\'e indices
of identifiable surface singularities, which is more convenient for
practical applications.

\paragraph*{Surface--bulk Poincar\'e relation.}
The construction is based on the Poincar\'e--Hopf theorem, a fundamental
result of topology, which states that for a vector field on a closed
manifold, the sum of the indices of its isolated zeros equals the Euler
characteristic of the manifold~\cite{Milnor1965}. For example,
for a 2D vector field tangent to the closed surface
$\partial\mathcal M$,
\begin{equation}
\sum_{\partial\mathcal M} I_k^{(2)}
=\chi(\partial\mathcal M)
=2\chi(\mathcal M).
\label{EqPoincare}
\end{equation}
For the 3D field in a finite particle, however, the form of the
Poincar\'e--Hopf theorem stated above is not directly applicable for two
reasons. First, the particle volume is a manifold with boundary. Second,
the magnetization at the boundary is not generally tangent to
$\partial\mathcal M$ and may have a normal component. The corresponding
boundary contributions must therefore be properly included in the index
balance.

The resulting boundary-index relation is derived in the End Matter.
To express the boundary contributions through surface data, we decompose
the magnetic field at the surface into its tangential and normal components,
$\mathbf M=\mathbf M_t+\mathbf M_n$.
The surface projection $\mathbf M_t$ is a vector field on the closed
manifold $\partial\mathcal M$, whose isolated zeros carry 2D Poincar\'e
indices $I_k^{(2)}$ satisfying Eq.~\eqref{EqPoincare}. When
$\mathbf M_n\neq0$, these zeros appear only in the tangential field and
are hereafter referred to as surface-projected singularities. They are not true Bloch points because the full magnetization field
is nonzero and perpendicular to the boundary at these points. To associate them with the 3D surface-to-bulk relation, we set
$s_k=+1$ when $\mathbf M_n$ points inward into the particle
($\downarrow$) and $s_k=-1$ when it points outward
out of the particle ($\uparrow$), and formally assign an effective boundary index 
$I_k^{(3)}=s_k I_k^{(2)}$.

If both $\mathbf M_t=0$, and $\mathbf M_n=0$, the point is a genuine surface Bloch point pinned at
the boundary, since the full field vanishes there; in this case
$I_k^{(3)}$ is its actual 3D Poincar\'e index, defined by the local
continuation through the boundary. With this convention, the surface--bulk
topological balance  connects the surface singularity structure with the
net topological charge of hidden bulk Bloch points,
\begin{equation}
\sum_{\mathcal M} I_i^{(3)}
=
-\frac{1}{2}\sum_{\partial\mathcal M} I_k^{(3)} .
\label{EqPoincareGeneral}
\end{equation}

\begin{figure}[!t]
\centering
\includegraphics[width=0.9\columnwidth]{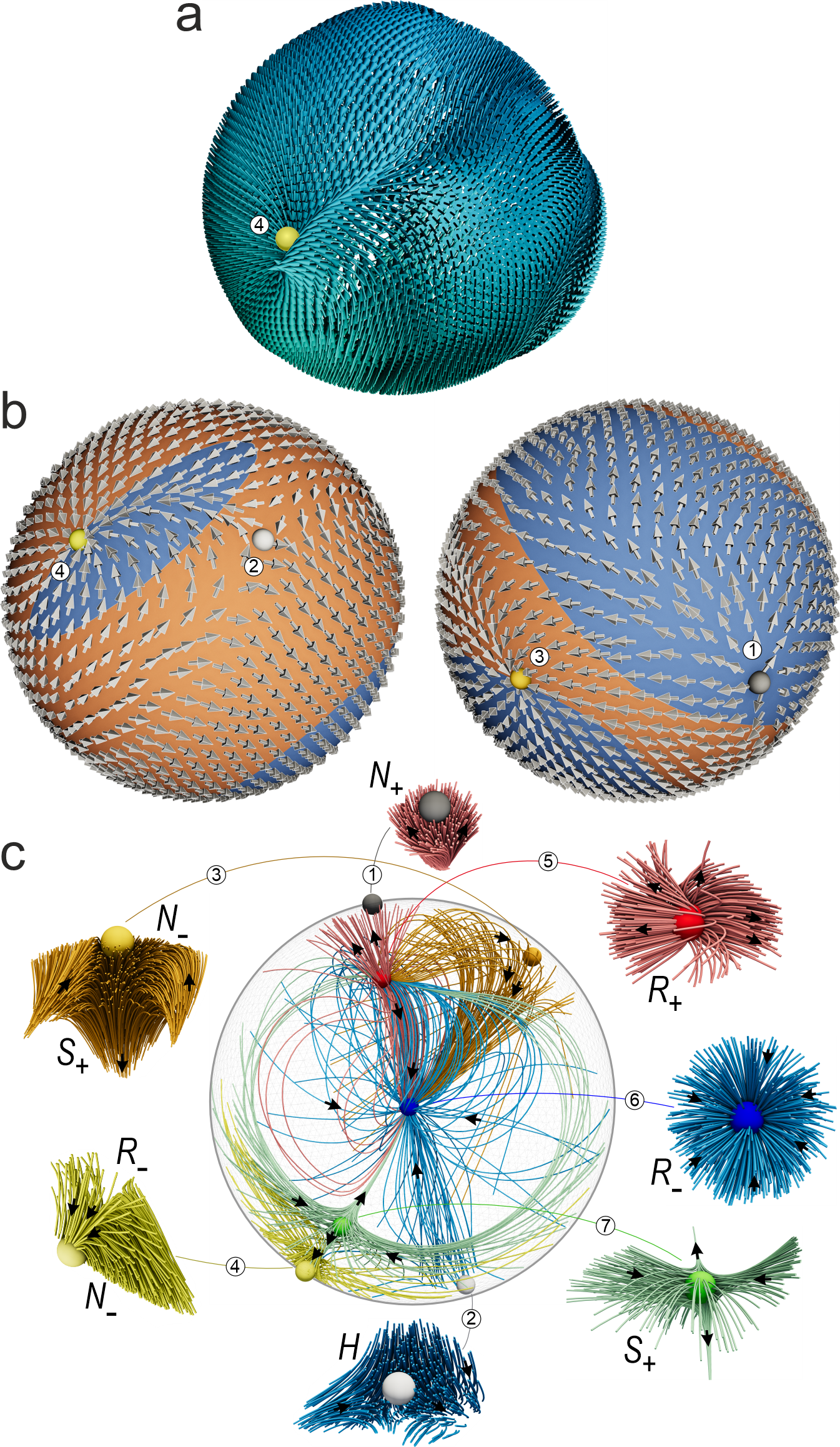}
\caption{Reconstruction of volume Bloch points from the surface field.
\textbf{a,} Vector field on the particle surface, with the visible surface Bloch point shown in yellow.
\textbf{b,} Two views of the tangential surface field $\mathbf{M}_t$,
showing surface-projected singularities in gray and surface Bloch points
in yellow. Light red and blue indicate inward ($\downarrow$) and outward
($\uparrow$) orientations of the normal component $\mathbf M_n$,
respectively.
\textbf{c,} 3D view of the internal field together with the
surface-projected singularities, surface and volume Bloch points. Local
field patterns of the surface and volume Bloch points are
shown on the left and right, respectively. Local field patterns for the surface-projected singularities are shown at the top and bottom. Their number, color coding, morphology,
and topological indices are summarized in
Table~\ref{TabModelPoints}.}
\label{FigReconstruction}
\end{figure}
\paragraph*{Applications and extensions.}
Equation~\eqref{EqPoincareGeneral} is the key relation of our approach, linking, together with the surface Poincar\'e relation, Eq.~\eqref{EqPoincare}, the surface singularity
structure to the bulk Bloch-point topology.
In particular, the net Poincar\'e index of hidden bulk Bloch points can be
determined directly from the morphology of surface singularities, as
illustrated in Fig.~\ref{FigPoints}, without reconstructing the field
throughout the volume or evaluating the global degree-of-mapping integral.
 
We now illustrate the procedure for the representative vector field shown
in Fig.~\ref{FigReconstruction}a, defined in a simply connected spherical
particle, for which
$\chi(\partial\mathcal M)=2\chi(\mathcal M)=2$. Its application to experimental surface magnetization data is described in the End Matter.
 The surface field is
decomposed into its tangential and normal components, $\mathbf M_t$ and
$\mathbf M_n$, as shown in Fig.~\ref{FigReconstruction}b. The vector map
of $\mathbf M_t$ reveals its isolated singularities, while the red and
blue colors indicate the inward and outward orientations of
$\mathbf M_n$, respectively.

Viewing the surface from different directions reveals four isolated
singularities, shown in Fig.~\ref{FigReconstruction}b. Two, located within
the blue and red domains, are surface-projected (SP) singularities with
$s_1=-1$ and $s_2=+1$, respectively; comparison with
Fig.~\ref{FigPoints}b identifies them as a 2D node $N_+$ and a hyperbolic point $H$. The local field patterns in the vicinity of these points are shown at the top and bottom of  Fig.~\ref{FigReconstruction}c.
The other two lie at the boundary between these domains, where
$\mathbf M_n=0$, and are genuine surface Bloch (SB) points. The local
field patterns around the identified surface singularities are shown on
the left of Fig.~\ref{FigReconstruction}c; comparison with
Fig.~\ref{FigPoints}d identifies the SB points as surface cuts of saddle
$S_+$ and radial $R_-$ volume Bloch points. The 2D and 3D
characteristics and corresponding Poincar\'e indices of all identified
surface singularities are listed in the upper part of
Table~\ref{TabModelPoints}. As a consistency check, their 2D indices
satisfy the surface Poincar\'e relation~\eqref{EqPoincare} for a simply
connected particle,
$I_1^{(2)}+I_2^{(2)}+I_3^{(2)}+I_4^{(2)}=2$.

\begin{table}[h]
\setlength{\abovecaptionskip}{0pt}
\vspace{-4pt}
\caption{Surface-projected singularities (SP), with the outward ($\uparrow$) or inward ($\downarrow$)
direction of the normal magnetization component $\mathbf M_n$, surface Bloch points (SB), and volume Bloch
points (VB) of the field in Fig.~\ref{FigReconstruction}. The corresponding
2D and 3D morphologies and Poincar\'e indices are indicated for each point.
Colors correspond to the points in Fig.~\ref{FigReconstruction}.}
\label{TabModelPoints}
\centering
\begin{ruledtabular}
\begin{tabular}{c l l}
Points   & at surface & in volume \\
\hline

1 \colordot{white!50!black} SP
  & Node $N_+$, \ \  $I_1^{(2)}=+1$
  & $\mathbf{M}_n\uparrow$, $s_1$=$-1$, \  \ \ $I_1^{(3)}=-1$  \\

2 \colordot{white!90!black} SP
  & Hyperb. $H$, $I_2^{(2)}=-1$
  & $\mathbf{M}_n\downarrow$,   $s_2$=+1, \ \ \   $I_2^{(3)}=-1$ \\

3 \colordot{orange!47!yellow!89!black} SB
  & Node $N_-$, \ \ $I_3^{(2)}=+1$
  & Saddle $S_{+}$, \ \ \ \  \ \ \ $I_3^{(3)}=+1$ \\

4 \colordot{yellow!50!white!91!black} SB
  & Node $N_-$, \ \  $I_4^{(2)}=+1$
  & Attracting $R_-$, \ \  $I_4^{(3)}=-1$ \\

\hline

5 \colordot{red!94!black} VB
  & \qquad ---
  & Repelling $R_+$,\ \ \ \ \   $I_5^{(3)}=+1$ \\

6 \colordot{blue!87.5!black} VB
  & \qquad ---
  & Attracting $R_-$, \  \ \    $I_6^{(3)}=-1$ \\

7 \colordot{green!50!yellow!55!white!91!black} VB
  & \qquad ---
  & Saddle $S_{+}$, \ \ \ \ \ \ \  \ $I_7^{(3)}=+1$ \\

\end{tabular}
\end{ruledtabular}
\vspace{-5pt}
\end{table}

With the surface singularities identified, Eq.~\eqref{EqPoincareGeneral}
gives the net Poincar\'e index of the volume Bloch points directly from
the surface data. For the simply connected particle considered here,
substitution of the data from Table~\ref{TabModelPoints} gives
$\sum_{\mathcal M}I_i^{(3)}=-\frac12\left(I_1^{(3)}+I_2^{(3)}+I_3^{(3)}+I_4^{(3)}\right)=+1$.
Since this inference relies only on local surface characteristics, the
same procedure can also be applied to faceted particles, for instance magnet nanocubes~\cite{Charilaou2020}, where edges and
corners may be smoothed without changing the topology.

Inspection of the model 3D field in Fig.~\ref{FigReconstruction}c reveals
three volume Bloch (VB) points, listed in the lower part of
Table~\ref{TabModelPoints}. Their local field patterns are shown on the
right of Fig.~\ref{FigReconstruction}c; comparison with
Fig.~\ref{FigPoints}c identifies them as repelling radial $R_+$, attracting
radial $R_-$, and saddle $S_+$ points, with
$I^{(3)}=+1,-1,+1$, respectively, giving the net index $+1$ in agreement
with the surface prediction.
The surface data determine only the net Bloch-point charge: for elementary
$I^{(3)}=\pm1$ points, the result obtained here implies one more $+1$
than $-1$ Bloch point, while their total number and individual
morphologies remain undetermined. Additional physical constraints, such
as energetics or restrictions specific to particular classes of vector
fields, can provide further information about their configuration.

Strong magnetostatic interactions can further restrict the morphologies allowed by the topological balance. By suppressing magnetic charge, they favor solenoidal flux-closure textures, whose ideal limit is characterized by $\nabla\cdot\mathbf M=0$ and $\mathbf M_n=0$. Under exact tangential conditions, all surface singularities are genuine surface Bloch points. The vanishing divergence excludes radial sources and sinks, allowing only saddle morphologies $S_+$ and $S_-$ for both surface and bulk Bloch points. Furthermore, the divergence-free condition implies $\lambda_1+\lambda_2+\lambda_3=0$, so at a surface Bloch point the two tangential eigenvalues determine the third, and hence its 3D Poincaré index from surface derivatives alone.  In real systems, these conditions hold only approximately.

In the complementary case, where the solenoidal component is weak and no
closed or recurrent field-line trajectories are formed, Morse--Smale
theory~\cite{Palis1969,PalisSmale1970,Nicolaescu2020} constrains the numbers and
types of singularities; see End Matter for details.
For surface singularities of $\mathbf M_t$ on a particle with ball topology,
\begin{equation}
n_{N_\pm}\ge1, \quad n_H-n_{N_\pm}\ge-1,
\label{EqMorseS}
\end{equation}
while for the bulk Bloch points
\begin{gather}
n_{R_\pm}^{\rm VB}
\ge
\frac{1}{2}\left(
1-n_{R_\pm}^{\rm SB}
-n_{N_\pm}^{\mathrm{SP}_{\downarrow/\uparrow}}
\right),
\nonumber \\
n_{S_\mp}^{\rm VB}
-
n_{R_\pm}^{\rm VB}
\ge
-\frac{1}{2}\left(1+T_\pm\right),
\label{EqMorse}
\end{gather}
where
$T_\pm=
(n_{S_\mp}^{\rm SB}-n_{R_\pm}^{\rm SB})
+n_H^{\mathrm{SP}_{\downarrow/\uparrow}}
+(n_{N_\pm}^{\mathrm{SP}_{\uparrow/\downarrow}}
-n_{N_\pm}^{\mathrm{SP}_{\downarrow/\uparrow}})$.
Here $n$ denotes the number of singularities, while its subscripts and
superscripts specify their type; the upper and lower signs and arrows are
taken in paired combinations, respectively.
For Fig.~\ref{FigReconstruction},
$n_{N_+}=1$, $n_H=1$, $n_{N_-}=2$,
$n_{R_+}^{\rm VB}=1$, $n_{S_-}^{\rm VB}=0$,
$n_{R_-}^{\rm VB}=1$, and $n_{S_+}^{\rm VB}=1$,
satisfying all Morse constraints.

The Poincar\'e-based surface--bulk description also applies to particles whose interiors are multiply 
connected. For example,
a solid torus (Fig.~\ref{FigPoints}a) has
$\chi(\mathcal M)=\chi(\partial\mathcal M)=0$, so topology does not
require either surface singularities or Bloch points. If surface
singularities are present, however, Eq.~\eqref{EqPoincareGeneral}
requires their net contribution to be compensated by the volume
Bloch-point charge.

The toroidal topology, characterized by vanishing Euler characteristics,
is particularly useful for describing periodic structures. For a film
periodic in the two in-plane directions, the periodic cell is
$\mathrm{T}^2\times \mathrm{I}$, where $\mathrm{I}$ represents the film thickness and the two
boundary surfaces are tori. Surface singularities are not topologically
required, but if present, their indices determine the net volume
Bloch-point charge through Eq.~\eqref{EqPoincareGeneral}. For a fully 3D
periodic system, the unit cell is the closed three-torus $\mathrm{T}^3$, with no
boundary, and the Bloch points must compensate each other,
$\sum_i I_i^{(3)}=0$.

To conclude, we establish a general surface--bulk topological relation for
Bloch points in finite magnetic particles. It allows hidden bulk
Bloch-point structure to be inferred from local surface characteristics,
while physical constraints further restrict the allowed morphologies and
configurations.

\section*{Acknowledgments}~~\newline
This work was supported by HORIZON-MSCA-SE-3D-TOPO action (GA-101236483). A.R. and Y.T. acknowledge the support from the Slovenian Research and Innovation Agency (projects J1-70018, 5110-18/2025-5 and program P1-0125) and the HORIZON-MSCA-COFUND-SQUASH project (GA-101177446). B.K. was partially supported by an NSERC Discovery Grant. O.A.T. acknowledges the support from the Australian Research Council (Grant No.~DP200101027) and the NCMAS grant.

\makeatletter

\makeatother


\newpage

\section*{End Matter}

\subsection*{Experimental Bloch point reconstruction from surface measurements}

The net topological charge of hidden volume Bloch points can be reconstructed from experimentally measured surface magnetization using the following procedure.

a) Obtain a vector map of the magnetization $\mathbf M$ over the entire particle surface, as illustrated in Fig.~\ref{FigReconstruction}a. Identify the visible surface Bloch points (SB) where the full magnetization vanishes. Assign their 2D Poincaré indices $I_k^{(2)}$ by comparing the local surface field with the characteristic patterns in Fig.~\ref{FigPoints}b. Determine their 3D indices $I_k^3$ by comparison with the representative structures in Figs.~\ref{FigPoints}c,d, guided by available experimental evidence, physical constraints, or assumptions, such as solenoidal magnetization allowing only saddle-type Bloch points.

b) Decompose the surface magnetization into its tangential component $\mathbf M_t$ and normal component $M_n$ and construct its surface map,  as illustrated in Fig.~\ref{FigReconstruction}b: a vector map showing the directions of $\mathbf M_t$ along the surface, and a color map of $M_n$, distinguishing inward and outward magnetization. Identify all isolated zeros of the tangential field $\mathbf M_t$, including the previously identified SB points and additional surface-projected (SP) singularities. Determine the 2D Poincaré indices $I_k^{(2)}$ for SP singularities by comparison with representative images in Fig.~\ref{FigPoints}b. Assign each SP point also an effective 3D index 
$I_k^{(3)}=s_k I_k^{(2)}$, where $s_k=+1$ for inward and $s_k=-1$ for outward normal magnetization, as indicated by the constructed surface color map.

c) Verify that the sum of the 2D indices of all SB and SP points equals the Euler characteristic of the particle surface, $\sum_k I_k^{(2)}=\chi(\partial\mathcal M)$, which is $2$ for spherical topology.

d) Calculate the net topological charge $\sum_{\mathrm{VB}} I_i^{(3)}$ of the hidden volume Bloch (VB) points using Eq.~\eqref{EqPoincareGeneral}.

e) Additional physical information, such as the solenoidal character of magnetization under strong magnetostatic interactions or a weakly twisted structure, may further constrain the morphology and spatial distribution of hidden Bloch points, as discussed in the final part of the main text.

\subsection*{Surface--bulk Poincar\'e relation}
\label{SecProofPH}

\begin{figure}[t]
\centering
\includegraphics[width=\columnwidth]{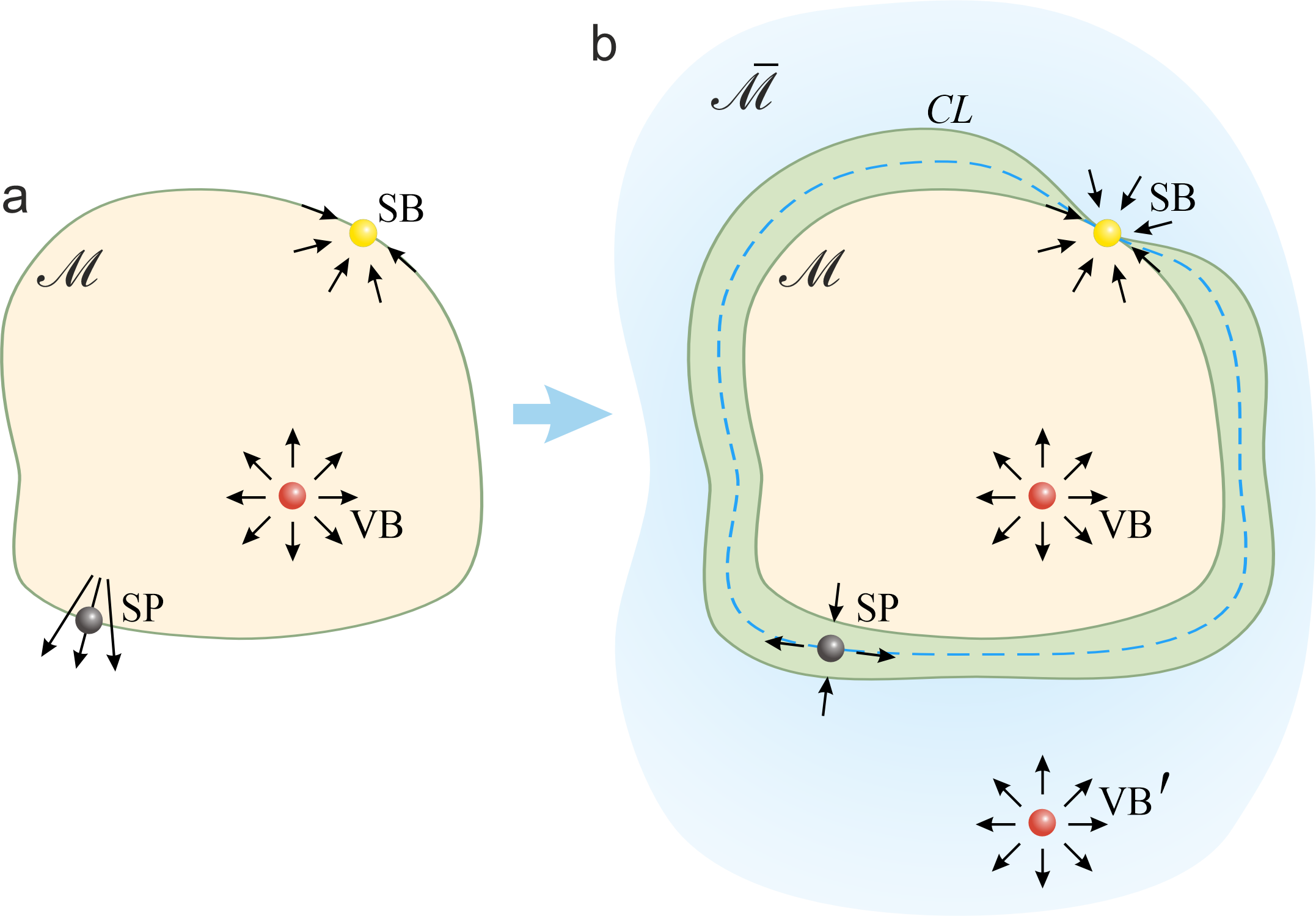}
\caption{Topological doubling of a particle manifold.
(a) The original manifold $\mathcal M$ containing a bulk Bloch point (VB),
a surface Bloch point (SB), and a zero of the tangential surface field at a surface-projected singularity (SP).
(b) The doubled manifold $\widetilde{\mathcal M}$, formed by gluing 
$\mathcal M$ to its reflected copy $\bar{\mathcal M}$ through a collar
neighborhood (\textit{CL}) of the boundary. A bulk singularity is
accompanied by its reflected counterpart (VB$'$), while the SB and SP
singularities on the common boundary generate the corresponding
contributions to the index balance on $\widetilde{\mathcal M}$.}
\label{FigTopology}
\end{figure}

A convenient way to obtain the surface-to-bulk relation is to use the
standard doubling construction for vector fields on manifolds with boundary
\cite{Pugh1968,GottliebSamaranayake1995}.
As illustrated in Fig.~\ref{FigTopology}, we take a reflected copy
$\bar{\mathcal M}$ of the particle manifold $\mathcal M$ and join the two
copies along their common boundary, represented locally by a thin collar
$CL\simeq\partial\mathcal M\times[-\varepsilon,\varepsilon]$.
The resulting double $\widetilde{\mathcal M}$ is a closed
3D manifold, which, for a particle with ball topology,
is the 3D sphere $\mathrm S^3$.

By the additivity of the Euler characteristic, the two copies
contribute $2\chi(\mathcal M)$, while their common boundary is counted
twice and must therefore be subtracted once. Since
$\widetilde{\mathcal M}$ is a closed 3D manifold, its Euler
characteristic vanishes~\cite{Milnor1965}, and hence
\begin{equation}
\chi(\widetilde{\mathcal M})
=
2\chi(\mathcal M)
-
\chi(\partial\mathcal M)
=
0.
\label{EqEulerDouble}
\end{equation}
The vector field is reflected together with the manifold and can be continued
smoothly through the collar. The tangential component is even across the
middle surface of the collar, whereas the normal component is odd, so that
the extended field reduces there to the tangential surface field
$\mathbf M_t$.

The effect of this construction on the singularities is shown in
Fig.~\ref{FigTopology}. A volume Bloch point (VB) is duplicated, producing
the original singularity and its reflected counterpart VB$'$, with the same
3D index. Their combined contribution is therefore
$2I_i^{(3)}$. A surface Bloch point (SB) is common to the two copies; with
the local continuation through the boundary used to define its 3D index,
the two truncated parts combine into a single completed 3D singularity and
contribute $I_j^{(3)}$.

A regular surface-projected singularity (SP) differs qualitatively. At such a
point $\mathbf M_t=0$ while $\mathbf M_n\neq0$, so the full field is
nonsingular in the original particle. After doubling, however, the odd
reflection of the normal component forces it to change sign across the
middle surface of the collar, and the SP becomes an isolated zero of the
extended 3D field. The added normal direction contributes a sign determined
by the incidence of the original field: its 3D index is
$+I_k^{(2)}$ when $\mathbf M_n$ points inward and $-I_k^{(2)}$ when
$\mathbf M_n$ points outward. With $s_k=+1$ and $-1$, respectively, this
contribution is $s_k I_k^{(2)}=I_k^{(3)}$, as defined in the main text.

Applying the conventional Poincar\'e--Hopf theorem to the closed manifold
$\widetilde{\mathcal M}$~\cite{Milnor1965} gives
\begin{equation}
2\sum_{\mathcal M} I_i^{(3)}
+
\sum_{\partial\mathcal M} I_k^{(3)}
=
\chi(\widetilde{\mathcal M})
=
0,
\label{EqPoincareDouble}
\end{equation}
which results in Eq.~\eqref{EqPoincareGeneral}.

\subsection*{Morse--Smale constraints}

Morse--Smale constraints are applicable when the field remains
gradient-like, without pronounced flux-closure, periodic,
or more general recurrent field-line trajectories. For a purely gradient
field, $\mathbf M=\nabla f$, the Jacobian takes the Hessian form,
$\hat J=\partial_\alpha M_\beta=\partial_\alpha\partial_\beta f$, and is
symmetric, with real eigenvalues and no local focal or rotational
component. A weak rotational component does not necessarily change the
index classification, whereas pronounced field-line circulation signals
departure from the gradient-like regime in which the Morse constraints
used below are applicable \cite{PalisSmale1970,Nicolaescu2020}.

At a nondegenerate critical point of the gradient field, the Morse index
$k$ is defined as the number of negative eigenvalues of $\hat J$
\cite{Milnor1963}. In 2D, $k=0,1,2$ correspond to the
morphologies $N_+$, $H$, and $N_-$, with $I^{(2)}=(-1)^k$. In 3D, $k=0,1,2,3$ correspond to the morphologies $R_+$, $S_-$,
$S_+$, and $R_-$, with $I^{(3)}=(-1)^k$.

The complementary global information is provided by the topology of the
$\nu$-dimensional manifold $\mathcal M$, characterized by its $\nu+1$
Betti numbers, $b_0,\ldots,b_\nu$~\cite{Milnor1963}. They count
the numbers of independent closed $k$-dimensional cycles of $\mathcal M$:
connected components for $k=0$, noncontractible loops for $k=1$, closed
surfaces for $k=2$, etc. For instance, for the sphere, $\mathrm{S}^2$,
$b_k=(1,0,1)$; for the torus, $\mathrm{T}^2$, $b_k=(1,2,1)$; for the solid ball,
$\mathrm{D}^3$, $b_k=(1,0,0,0)$; for the solid torus,
$\mathrm{D}^2\times \mathrm{S}^1$, $b_k=(1,1,0,0)$; and for 3D
sphere $\mathrm{S}^3$, $b_k=(1,0,0,1)$;~\cite{Milnor1963}. They provide more detailed topological
information than the Euler characteristic, which contains only their
alternating sum, $\chi=\sum_{k=0}^{\nu}(-1)^k b_k$.

Morse theory connects these two descriptions by relating the numbers
$n_k$ of critical points of Morse index $k$ to the Betti numbers through the Morse inequalities~\cite{Smale1960,Milnor1963},
\begin{equation}
\sum_{j=0}^{k}(-1)^{k-j}n_j
\ge
\sum_{j=0}^{k}(-1)^{k-j}b_j,
\qquad k\le \nu ,
\label{EqMorseGeneral}
\end{equation}
which also imply the weaker relations $n_k\ge b_k$. For $k=\nu$,
Eq.~\eqref{EqMorseGeneral} becomes the equality
$\sum_{k=0}^{\nu}(-1)^kn_k=\chi(\mathcal M)$, recovering the
Poincar\'e--Hopf relation in terms of the index classification. 

Applied directly to the tangential field $\mathbf M_t$ on the surface
$\mathrm{S}^2$, these inequalities give Eq.~\eqref{EqMorseS}.
To obtain constraints for the particle volume in the presence of a boundary,
we use the same doubling construction,  $\widetilde{\mathcal M}=\mathrm{S}^3$. Each volume Bloch
point appears twice on the double, whereas each surface Bloch point appears
once. Surface-projected singularities generate additional critical points
in the collar. Their Morse types are fixed by the 2D morphology and the
normal-field direction:
$N_\pm^{\mathrm{SP}_{\downarrow/\uparrow}}\to R_\pm$,
$H^{\mathrm{SP}_{\downarrow/\uparrow}}\to S_\mp$, and
$N_\pm^{\mathrm{SP}_{\uparrow/\downarrow}}\to S_\mp$,
with the upper and lower signs taken consistently.

Accordingly, the numbers of critical points of the doubled field are
\begin{align}
n_{R_\pm} &=
2n_{R_\pm}^{\rm VB}
+n_{R_\pm}^{\rm SB}
+n_{N_\pm}^{\mathrm{SP}_{\downarrow/\uparrow}},
\nonumber\\
n_{S_\mp} &=
2n_{S_\mp}^{\rm VB}
+n_{S_\mp}^{\rm SB}
+n_H^{\mathrm{SP}_{\downarrow/\uparrow}}
+n_{N_\pm}^{\mathrm{SP}_{\uparrow/\downarrow}}.
\label{EqMorseCounts}
\end{align}
Substituting Eq.~\eqref{EqMorseCounts} into the Morse
inequalities~\eqref{EqMorseGeneral} for $\mathrm{S}^3$ yields
Eq.~\eqref{EqMorse} of the main text. For other particle topologies, the
appropriate constraints follow from Eq.~\eqref{EqMorseGeneral} using
the Betti numbers of the corresponding manifolds.

\end{document}